\documentclass[aps,physrev,reprint,superscriptaddress]{revtex4-2}

\usepackage{graphicx}
\usepackage{siunitx}
\usepackage{amsmath}
\DeclareSIUnit{\dBm}{dBm}

\begin{document}

\title{Inverse-designed amplitude-encoded magnonic majority gate}

\author{Fabian Majcen}
\email[Contact author: ]{fabian.majcen@univie.ac.at}
\affiliation{Faculty of Physics, University of Vienna, Vienna, Austria}
\affiliation{Vienna Doctoral School in Physics, University of Vienna, Vienna, Austria}
\author{Boris Valenta}
\affiliation{Faculty of Physics, University of Vienna, Vienna, Austria}
\author{Rostyslav O. Serha}
\affiliation{Faculty of Physics, University of Vienna, Vienna, Austria}
\author{Noura Zenbaa}
\affiliation{Faculty of Physics, University of Vienna, Vienna, Austria}
\author{Ihor I. Syvorotka}
\affiliation{Department of Crystal Physics and Technology, Scientific Research Company ``Electron-Carat'', Lviv 79031, Ukraine}
\affiliation{Department of Semiconductor Electronics, Lviv Polytechnic National University, Lviv 79013, Ukraine}
\author{Claas Abert}
\affiliation{Faculty of Physics, University of Vienna, Vienna, Austria}
\author{Dieter Suess}
\affiliation{Faculty of Physics, University of Vienna, Vienna, Austria}
\author{Franz Vilsmeier}
\affiliation{Faculty of Physics, University of Vienna, Vienna, Austria}
\author{Florian Bruckner}
\affiliation{Faculty of Physics, University of Vienna, Vienna, Austria}
\author{Andrii V. Chumak}
\email[Contact author: ]{andrii.chumak@univie.ac.at}
\affiliation{Faculty of Physics, University of Vienna, Vienna, Austria}

\date{\today}

\begin{abstract}
Majority gates are an efficient building block for unconventional computing, since a single gate can replace about ten transistors in electronics. Several spin-wave majority gates have been demonstrated, but most of them encode the logic states in the phase, which gives unequal output amplitudes for the same logic state and prevents direct cascading. Alternatively, in amplitude encoding, the inputs are switched on or off, and the output represents logic 0 when it is low (below 10\% of the maximum transmission) and logic 1 when it is high (above 90\%). A majority gate must give a low output when none or one of its inputs is active and the same high output when two or three are active. In a linear medium, however, two outputs that are low individually cannot superpose to a high output. An amplitude-encoded majority gate therefore requires a nonlinear medium, whose response is too complex for direct design. Here, we demonstrate that inverse design overcomes this complexity and realizes a three-input majority gate in the nonlinear regime with equal output levels for the same logic state. The gate is trained directly in the experiment, where a reconfigurable magnetic field landscape, written by a 7 $\times$ 7 array of current coils onto a 30-micrometer-thick yttrium iron garnet film, is optimized by an evolutionary algorithm. All input states meet the 90/10 condition over a bandwidth of 0.71 MHz, and both a control optimization in the linear regime and a power study confirm that the nonlinearity is required. Inverse design in the nonlinear regime thus opens a route to the cascading of magnonic logic elements.
\end{abstract}

\maketitle

\section{Introduction}
\label{sec:intro}
Complementary metal-oxide-semiconductor (CMOS) logic has been scaled down for more than five decades but is approaching its limits in energy per operation and power density~\cite{nikonov2015benchmarking,roadmap2024unconventionalcomputing}. Magnonics, in which magnons, the quanta of spin waves, carry and process information instead of electrons, is one of the alternative platforms: spin waves propagate without Joule heating, cover frequencies from the sub-GHz to the THz range with wavelengths down to nanometers, and give access to pronounced nonlinear phenomena in the same medium that carries them~\cite{def2010magnonics,reviewmagnonspintronics2015,pirro2021coherentmagnonics,roadmap2021magnonics,roadmap2022spinwavecomputing,nonlinearexcitation2023wang,review2026spinwaverf}. Yttrium iron garnet (YIG) is the material of choice for propagating spin waves due to its exceptionally low damping~\cite{serga2010yigmagnonics}. Spin-wave logic gates with one and two inputs have been demonstrated experimentally in Mach--Zehnder-type interferometers~\cite{logicgate2005kostylev,logicgate2008schneider} and waveguide crossings~\cite{waveguidecross2023logicgate}. Further numerical demonstrations include a directional-coupler-based half-adder~\cite{directionalcoupler2018reconfigurable,halfadder2020directionalcoupler}, and circuit architectures have been formulated on top of these gates~\cite{magnoniclogiccircuits2010khitun,reviewspinwavecomputing2020}.

A majority gate is a Boolean gate with an odd number of inputs whose output takes the logic state of the majority of its inputs. Fixing one input of a three-input majority gate turns it into an (N)AND or (N)OR gate, and majority-based synthesis yields smaller and shallower circuits than AND-inverter synthesis~\cite{mig2016amaru}: a full adder requires three majority gates and two inverters instead of 28 transistors in CMOS~\cite{magnoniclogiccircuits2010khitun,reviewmagnonspintronics2015}. Shallow circuits matter even more for spin waves, since every stage adds insertion loss~\cite{reviewnanoscalemagnonicnetworks2024}. Several spin-wave majority gates have therefore been proposed~\cite{majoritygate2014klinglermodeselection,majoritygate2016bracherphaseintensity,majoritygate2017zografosnanoscale,majoritygate2020fanout,majoritygate2020parkchanneling} and realized, from macroscopic YIG structures to submicrometer waveguides~\cite{majoritygate2017kanazawasnell,majoritygate2017fischerexperimental,majoritygate2020talmellireconfigurable}. These gates encode the logic states in the phase of the spin waves at a fixed amplitude, which is the natural choice for a direct design: the output phase follows the majority of the inputs by simple constructive and destructive interference of three waves. However, in a linear medium the output amplitude then depends on the input combination, the unanimous state being three times larger than the two-input states, so that none of these gates delivers an output that can directly serve as the input of a next gate. Restoring equal amplitudes requires an additional nonlinear normalization stage between gates~\cite{normalization2021mahmoud,nonlinearexcitation2023wang,repeater2024wang,cascadedlogic2026guo}. In addition, the phase can only be read out against a reference wave or after a phase-to-intensity conversion stage~\cite{majoritygate2016bracherphaseintensity,majoritygate2020talmellireconfigurable,majoritygate2024vanzegbroeckthreshold}.

Amplitude encoding, in which a logic 1 is a wave and a logic 0 is no wave at the inputs, can avoid both problems: the output is read by a simple power measurement, the inputs are set by switches, and a logic 0 costs no energy, whereas under phase encoding both logic states carry a wave that dissipates. It has been used in one- and two-input spin-wave gates~\cite{logicgate2008schneider,invdesign2025logicgates} and, recently, in a majority gate whose output is emitted by a bistable pump antenna once the input waves exceed its threshold~\cite{cascadedlogic2026guo}. If the input waves themselves form the output, an amplitude-encoded majority gate faces a fundamental limit. In a linear medium, the output for two active inputs is the sum of the two single-input outputs and can at most double the amplitude of the larger one, which limits the contrast between the logic-1 and logic-0 states to \qty{6.02}{\decibel} for any geometry (Sec.~\ref{sec:discussion}). An amplitude-encoded majority gate therefore requires a nonlinear medium, in which the spin waves themselves change the properties of the medium, so that the superposition on which direct design relies no longer holds. Inverse design, established in photonics~\cite{molesky2018inversedesignnanophotonics,jensen2011topologyoptphotonics}, reverses the design process: the functionality is defined first, and a feedback-loop optimizer finds the design variables. In magnonics, the method has been applied to the geometry and topology of the device~\cite{invdesign2021magnonicdevices,invdesign2025levelset,invdesign2026topology2d}, to the field landscape~\cite{invdesign2021neuralnetwork} and to the saturation magnetization~\cite{mllens2022kiechle}, so far mostly in simulation. Its status and prospects, including the combination with artificial intelligence, are summarized in a recent perspective~\cite{perspective2026aimagnonics}. Our previous work introduced a platform that is trained directly in the experiment, in which $7\times7$ current loops write a reconfigurable field landscape onto a YIG film, and demonstrated linear rf components as well as nonlinear one- and two-input logic gates~\cite{invdesign2025universaldevice,invdesign2025logicgates}. Since every evaluation is a measurement, the optimizer uses the actual nonlinear response of the device, which makes this approach particularly suited to the nonlinear regime.

Here, we report an amplitude-encoded three-input magnonic majority gate obtained by inverse design in the nonlinear regime of a \qty{30}{\micro\meter}-thick YIG film, which extends inverse-designed logic from one and two inputs~\cite{invdesign2025logicgates} to three. At an input power of \qty{23}{\dBm} per input, all input states satisfy the 90/10 condition defined in Sec.~\ref{sec:methods} over a bandwidth of \qty{0.71}{\mega\hertz}. Within the optimized window of \qty{0.5}{\mega\hertz}, the worst-case contrast ratio of \qty{11.1}{\decibel} lies \qty{5}{\decibel} above the linear ceiling. A control optimization in the linear regime stays below this ceiling, and a power study locates the onset of the nonlinearity between \qty{7.5}{\dBm} and \qty{15}{\dBm}. The linear ceiling is derived in Sec.~\ref{sec:discussion}.

\section{Device and Inverse-Design Method}
\label{sec:methods}
The spin-wave medium is a \qty{21}{\milli\meter}$\times$\qty{15}{\milli\meter}, \qty{30}{\micro\meter}-thick YIG film grown by liquid phase epitaxy on a gadolinium gallium garnet (GGG) substrate. In contrast to our previous platform~\cite{invdesign2025universaldevice,invdesign2025logicgates}, the out-of-plane bias field $H_0$ is provided by two neodymium permanent magnets with steel pole pieces and a steel yoke that closes the magnetic circuit. This passive setup gives $\mu_0 H_0 = {}$\qty{255.6}{\milli\tesla} at the sample position with a drift of about \qty{5}{\micro\tesla} per hour at constant temperature. Changes of the laboratory temperature shift the spin-wave spectrum through the field of the magnets and the saturation magnetization of the film, which partly compensate each other. Over several hours, the spectrum can shift by more than the optimized window, so that a configuration may later operate at a shifted frequency. The out-of-plane field results in forward volume magnetostatic spin waves, which are isotropic in the film plane and have a wavelength of $\lambda \approx {}$\qty{0.4}{\milli\meter} at the operating frequency of \qty{2.65}{\giga\hertz}.

\begin{figure}[tb]
\centering
\includegraphics[width=\linewidth]{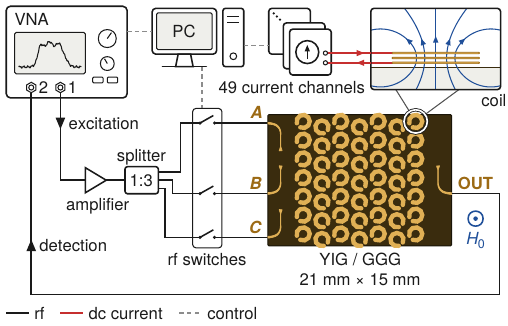}
\caption{\label{fig:setup_schematic} Experimental setup. A vector network analyzer (VNA) excites and detects spin waves via microstrip transducers, custom current sources with 49 channels drive the coils on the printed circuit board, and a PC automates the experiment. The inset shows a side view of one coil, formed by three stacked loops and driven by its own current channel, with its magnetic field. Film, transducers and coils are drawn to scale in both views. $H_0$ is the out-of-plane bias field.}
\end{figure}

Spin waves are excited and detected by propagating spin-wave spectroscopy (Fig.~\ref{fig:setup_schematic}). A vector network analyzer (VNA) drives three input transducers from port 1 and measures the complex transmission $S_{21}$ to one output transducer at port 2. The microstrip transducers have a width of \qty{50}{\micro\meter} and a straight section of about \qty{1.4}{\milli\meter}. The signal of port 1 is amplified, divided by a 1:3 power splitter and switched on or off for each input by microwave switches. The power per input is defined at the splitter output and ranges from \qty{-20}{\dBm} to \qty{25}{\dBm}. Unless stated otherwise, the VNA sweeps 601 points over \qty{5}{\mega\hertz} around \qty{2.65}{\giga\hertz}, the frequency at which the three single-input transmissions match best before the optimization, with an intermediate frequency (IF) bandwidth of \qty{30}{\kilo\hertz}; the spectra in the figures show the central \qty{1}{\mega\hertz}.

The field landscape is written by a custom printed circuit board (PCB) with a $7\times7$ array of dc current coils, placed on top of the YIG film between the input and output transducers with a \qty{50}{\micro\meter} polyester (Mylar) spacer, so that, together with the solder mask of about \qty{20}{\micro\meter}, the bottom loop lies about \qty{70}{\micro\meter} above the film. This PCB is the second difference to our previous platform~\cite{invdesign2025universaldevice,invdesign2025logicgates}, in which single loops with a diameter of about \qty{1.1}{\milli\meter} were placed in a design region of the same size, \qty{15}{\milli\meter}$\times$\qty{15}{\milli\meter}. Here, each coil consists of three stacked loops with an outer diameter of \qty{2}{\milli\meter}, and the columns of coils are staggered so that no straight path between the inputs and the output avoids the coils. Each coil has a resistance of about \qtyrange{35}{90}{\milli\ohm} including its traces on the PCB and is driven by its own channel of the custom current sources, which provide up to \qty{1}{\ampere}. At the maximum current of \qty{500}{\milli\ampere} used here, a single coil produces a simulated out-of-plane field of about \qty{1.1}{\milli\tesla} at the film surface, which shifts the local spin-wave dispersion by about \qty{30}{\mega\hertz}. The local field of the coils changes the spin-wave wavelength and thus the accumulated phase, which shapes the interference pattern at the output and thereby the device function.

The optimization is fully automated and uses the covariance matrix adaptation evolution strategy (CMA-ES)~\cite{hansen2001cmaes} with a population of 30 and an initial step size of $\sigma_0 = \qty{100}{\milli\ampere}$. The currents are restricted to steps of \qty{30}{\milli\ampere} and bounded to $\pm\qty{500}{\milli\ampere}$, which gives 35 values per coil and $35^{49} \approx 4.6\times10^{75}$ possible configurations. Each evaluation, in which all currents are reset to zero for \qty{2}{\second}, the new currents are set and the seven input states are measured one after another, takes \qtyrange{12}{13}{\second} in total.

The objective is evaluated on the seven input states $s = ABC$ with at least one input active, which the majority truth table splits into the logic-1 states $\mathcal{L}_1 = \{011, 101, 110, 111\}$ and the logic-0 states $\mathcal{L}_0 = \{001, 010, 100\}$. The all-off state 000 is measured once as the electromagnetic background with all microwave lines switched off. It lies far below all other states and is not part of the optimization. For each state the transmission
\begin{equation}
T_s = \frac{|S_{21}^{(s)}|^2}{|S_{21}^{\text{ref}}|^2}
\label{eq:transmission}
\end{equation}
is the transmitted power relative to the reference $|S_{21}^{\text{ref}}|^2$, the highest transmission of any logic-1 state at any frequency point of the evaluated window, and is capped at 1. Since only the magnitude of $S_{21}$ enters, the logic states are encoded in the spin-wave amplitude. A state counts as logic 1 if its transmission lies above \qty{90}{\percent} and as logic 0 if it lies below \qty{10}{\percent}, which defines the 90/10 condition. It requires a contrast ratio, the ratio between the lowest logic-1 and the highest logic-0 transmission, of at least \qty{9.54}{\decibel}, the 90/10 threshold. The objective
\begin{equation}
O_{\text{maj}} = \sqrt{\left(\prod_{s\in\mathcal{L}_1} T_s\right)^{1/4}\left(\prod_{s\in\mathcal{L}_0} (1-T_s)\right)^{1/3}}
\label{eq:objective}
\end{equation}
combines the geometric means of both groups with equal weight, rewards high $T_s$ for the logic-1 states and low $T_s$ for the logic-0 states and is quoted in percent. A gate that satisfies the 90/10 condition always reaches $O_{\text{maj}} \geq \qty{90}{\percent}$, whereas a score above \qty{90}{\percent} alone does not guarantee the condition, since one state outside its range can be compensated by the others. For a frequency window, the objective is evaluated at every frequency point of the window and the values are combined by their geometric mean.

\section{Results}
\label{sec:results}
\subsection{Majority gate in the nonlinear regime}
\label{sec:results-nonlinear}
\begin{figure*}[tb]
\centering
\includegraphics[width=\linewidth]{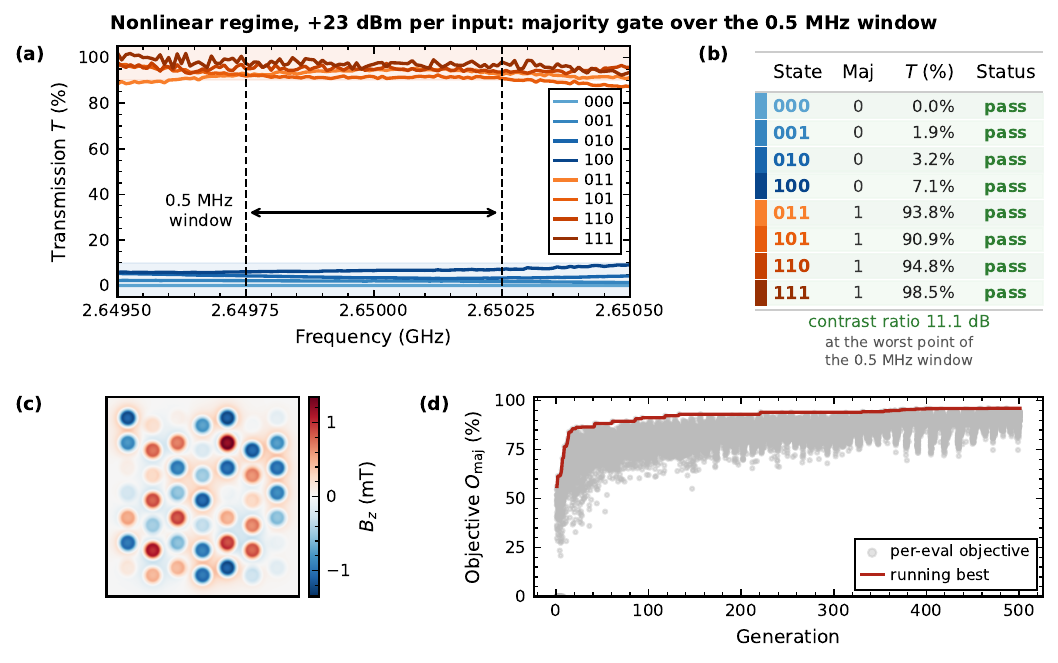}
\caption{\label{fig:operation}
(a) Transmission spectra of all eight input states of the majority gate optimized for a \qty{0.5}{\mega\hertz} frequency window at an input power of \qty{23}{\dBm} per input, normalized to the highest transmission of any logic-1 state within the window. The shaded regions mark the logic-1 ($>\qty{90}{\percent}$) and logic-0 ($<\qty{10}{\percent}$) ranges of the 90/10 condition, and the dashed lines the optimized window. (b) Logic table with the transmission of each state at the frequency of lowest contrast within the window, giving the worst-case contrast ratio of \qty{11.1}{\decibel}. The all-off state 000 is the electromagnetic background. (c) Optimized field landscape, the simulated out-of-plane field $B_z$ at the film surface produced by the coil currents, with positive values parallel to $H_0$, in the orientation of the top view of Fig.~\ref{fig:setup_schematic} with the inputs on the left. (d) Objective $O_\text{maj}$ for each evaluation (gray) and as running best (red) over 500 generations of 30 evaluations each.}
\end{figure*}
The majority gate was realized at a power of \qty{23}{\dBm} per input. Figure~\ref{fig:operation}(a) shows the transmission spectra of the device optimized for a window of \qty{0.5}{\mega\hertz} around \qty{2.65}{\giga\hertz}, with the objective evaluated at the 61 frequency points of this window. The 90/10 condition is fulfilled over the entire window with a contrast ratio of at least \qty{11.1}{\decibel}, reached \qty{192}{\kilo\hertz} above the center frequency. It also holds beyond the window, over a total bandwidth of \qty{0.71}{\mega\hertz}. At the frequency of lowest contrast [Fig.~\ref{fig:operation}(b)], the logic-1 states lie between \qty{90.9}{\percent} and \qty{98.5}{\percent} and the logic-0 states between \qty{1.9}{\percent} and \qty{7.1}{\percent}. The strongest logic-1 transmission lies \qty{30.7}{\decibel} below the power per input. The phases of the four logic-1 outputs span \qty{129}{\degree} at the center frequency and between \qty{126}{\degree} and \qty{133}{\degree} across the window.

The optimization ran for \num{15000} evaluations, or 500 generations, which took about two days [Fig.~\ref{fig:operation}(d)]. Of these, 12 met the 90/10 condition across the whole window, none of them before evaluation 9957. They are spread over more than \qty{15}{\hour} of the optimization, and from evaluation 10500 on about half of all evaluations reach an objective of at least \qty{90}{\percent}, so that the optimization keeps the device close to the gate condition over many hours. The configuration shown [Fig.~\ref{fig:operation}(c)] is the one among them with the highest worst-case contrast. It was found at evaluation \num{14280} and has an objective of \qty{95.2}{\percent}, slightly below the highest objective of the run of \qty{96.2}{\percent}.

\subsection{Control optimization in the linear regime}
\label{sec:results-linear}
\begin{figure*}[tb]
\centering
\includegraphics[width=\linewidth]{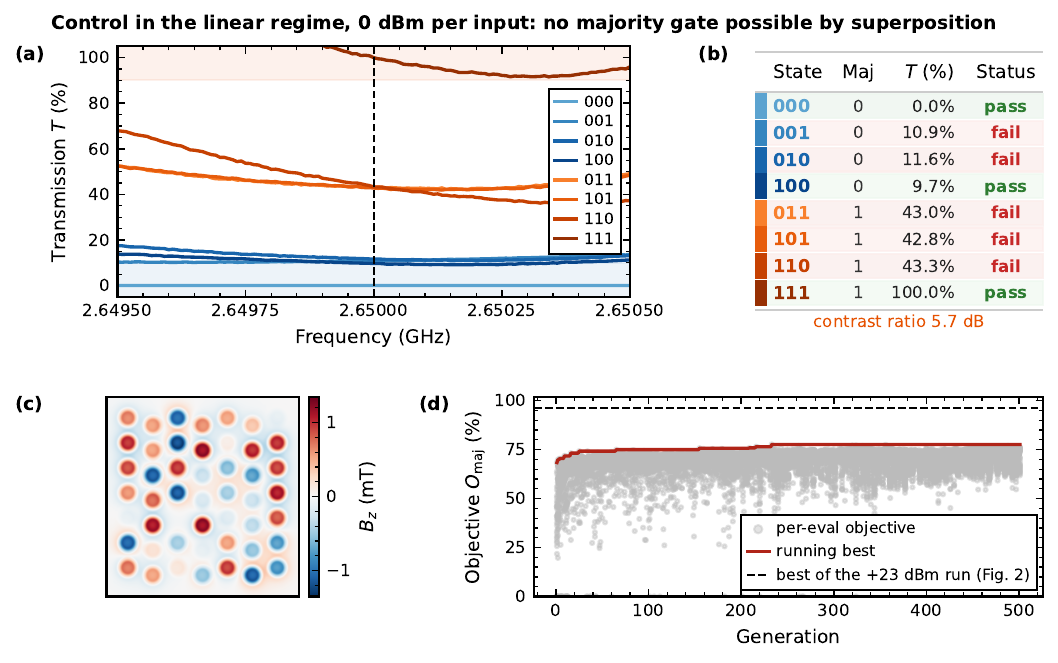}
\caption{\label{fig:lowpower}
Control optimization in the linear regime at an input power of \qty{0}{\dBm} per input. (a) Transmission spectra of all eight input states. The dashed line marks \qty{2.65}{\giga\hertz}, the frequency at which the objective is evaluated. (b) Logic table at \qty{2.65}{\giga\hertz}. Apart from the background state 000, only the reference state 111 and the single-input state 100 meet their condition. (c) Optimized field landscape, the simulated out-of-plane field $B_z$ at the film surface produced by the coil currents, with positive values parallel to $H_0$, in the orientation of the top view of Fig.~\ref{fig:setup_schematic} with the inputs on the left. (d) Convergence of the optimizer over 500 generations. The dashed line marks the highest objective of the \qty{23}{\dBm} optimization of Fig.~\ref{fig:operation}, which was scored over the \qty{0.5}{\mega\hertz} window and not at a single frequency.
}
\end{figure*}
As a control, the optimization was repeated at an input power of \qty{0}{\dBm} per input, where the spin waves superpose linearly and no working gate is expected, with the same parameters and budget but with the objective evaluated at \qty{2.65}{\giga\hertz} only, a less demanding task than the frequency window of Sec.~\ref{sec:results-nonlinear}. The logic table in Fig.~\ref{fig:lowpower}(b) shows that, apart from the reference state 111 and the background state 000, only the single-input state 100 meets its condition. The single-input states at \qtyrange{9.7}{11.6}{\percent}, the two-input states at \qtyrange{42.8}{43.3}{\percent} and the unanimous state at \qty{100}{\percent} are close to the levels of \qty{11.1}{\percent}, \qty{44.4}{\percent} and \qty{100}{\percent} expected for three equal, in-phase contributions. The configuration shown is the one with the highest contrast ratio of the run, \qty{5.66}{\decibel}, just below the linear ceiling of \qty{6.02}{\decibel} derived in Sec.~\ref{sec:discussion}; Eq.~(\ref{eq:objective}) applied to the table gives \qty{68.9}{\percent}, close to the \qty{69.6}{\percent} of the equal in-phase case. In the linear regime, the optimization thus stays at the ceiling that superposition imposes, and an amplitude-encoded majority gate requires the nonlinear regime.

The running best in Fig.~\ref{fig:lowpower}(d) reached \qty{74.2}{\percent} after 25 generations and \qty{77.6}{\percent} after 232 generations, with no further improvement in the remaining 268 generations, far below the \qty{90}{\percent} that every configuration satisfying the 90/10 condition reaches. The maximum of Eq.~(\ref{eq:objective}) under exact linear superposition is \qty{70.5}{\percent} for any amplitudes and phases of the three single-input contributions. The slightly higher values of the run arise from heating of the film by the coil currents, which shifts the spectrum slightly upward while the seven states are measured one after another. Corrected for this shift, the best evaluations of the run score \qtyrange{68}{70}{\percent}. The optimization brings the logic-1 outputs closer in phase, from a spread of \qty{142}{\degree} with all coils off to \qty{15}{\degree}, since constructive interference is the only way for a two-input state to exceed a single-input state in the linear regime, and the multi-input outputs differ from the sum of the single-input outputs by at most \qty{4}{\degree}. In the nonlinear gate of Fig.~\ref{fig:operation}, in contrast, the logic-1 phases span \qty{129}{\degree} and the multi-input outputs deviate from this sum by up to \qty{89}{\degree}. The gate of Fig.~\ref{fig:operation} therefore does not operate by linear superposition.

\subsection{Power study}
\label{sec:results-powerstudy}
\begin{figure}[tb]
\centering
\includegraphics[width=\linewidth]{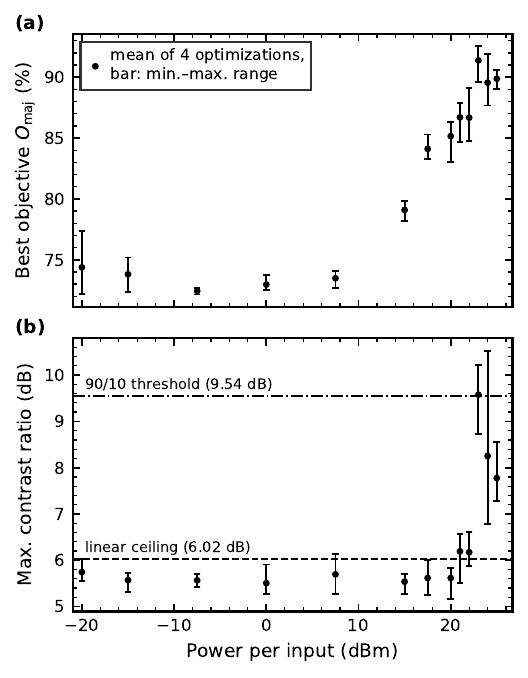}
\caption{\label{fig:powerstudy}
(a) Best objective $O_\text{maj}$ as a function of the power per input, as mean of four independent optimizations with 2000 evaluations each, evaluated at \qty{2.65}{\giga\hertz}, with a bar from their minimum to their maximum. (b) Highest contrast ratio reached in each optimization, as mean of the four optimizations with a bar from their minimum to their maximum. The dashed line marks the linear ceiling of \qty{6.02}{\decibel} and the dash-dotted line the 90/10 threshold of \qty{9.54}{\decibel}.
}
\end{figure}
A power study locates the transition between the two regimes. Input powers from \qty{-20}{\dBm} to \qty{25}{\dBm} were used with four independent optimizations of 2000 evaluations each per power, with the objective evaluated at \qty{2.65}{\giga\hertz} only. Each evaluation sweeps 101 points over \qty{3}{\mega\hertz} with an IF bandwidth of \qty{10}{\kilo\hertz} up to \qty{15}{\dBm} and \qty{500}{\kilo\hertz} above. In Fig.~\ref{fig:powerstudy}(a), the mean best objective stays at about \qty{73}{\percent} up to \qty{7.5}{\dBm}, slightly above the linear maximum of \qty{70.5}{\percent} for the reason given in Sec.~\ref{sec:results-linear}, increases from \qty{15}{\dBm} on and reaches its maximum of about \qty{91}{\percent} at \qty{23}{\dBm}, before it decreases slightly at higher powers.

The highest contrast ratio of each optimization, shown in Fig.~\ref{fig:powerstudy}(b), can be compared directly with the linear ceiling. Up to \qty{20}{\dBm} the mean contrast stays below \qty{6.02}{\decibel}, and the highest single value of \qty{6.13}{\decibel} at \qty{7.5}{\dBm} exceeds it by only \qty{0.11}{\decibel}. Corrected for the shift of the spectrum during an evaluation (Sec.~\ref{sec:results-linear}), it drops to \qty{5.88}{\decibel}. The \num{15000}-evaluation run of Sec.~\ref{sec:results-linear} confirms that a larger budget does not lift this ceiling. Above \qty{20}{\dBm} the contrast ratio exceeds the linear ceiling and reaches the 90/10 threshold of \qty{9.54}{\decibel} on average at \qty{23}{\dBm}, even with the short budget. Thus, the nonlinear effects set in between \qty{7.5}{\dBm} and \qty{15}{\dBm}, and \qty{23}{\dBm} is the optimum for the present device. At \qty{24}{\dBm} and \qty{25}{\dBm} the mean contrast decreases again. At \qty{24}{\dBm}, one of the four optimizations still exceeded the 90/10 threshold, compared with three at \qty{23}{\dBm} and none at \qty{25}{\dBm}.

\section{Discussion}
\label{sec:discussion}
\subsection{Linear ceiling}
In a linear medium, the output is the superposition of the contributions of the active inputs. Let $A_i$ be the complex output amplitude with input $i$ alone active, which for a fixed power per input is proportional to $S_{21}^{(i)}$. With amplitude encoding every single-input state is a logic 0 of the majority function, so $|A_i| \le \varepsilon$, where $\varepsilon$ is the largest output amplitude tolerated for a logic 0. A two-input state is a logic 1, but superposition limits it to
\begin{equation} |A_{ij}| = |A_i + A_j| \le |A_i| + |A_j| \le 2\varepsilon. \label{eq:superposition} \end{equation}
Equality holds for equal, in-phase $A_i$, so the factor of 2, or \qty{6.02}{\decibel} in power, is a ceiling and not a loose estimate, and since the bound uses only $|A_i| \le \varepsilon$, it is independent of geometry, coupling strength, transducer placement and the number of inputs. An always-on feed line, as used in our previous realization of negated gates~\cite{invdesign2025logicgates}, adds a contribution $A_{000}$ with $|A_{000}| \le \varepsilon$ to every state, so that $|A_{ij}| = |A_i + A_j - A_{000}| \le 3\varepsilon$, where $A_i$ includes the feed contribution. The ceiling rises to \qty{9.54}{\decibel}, which reaches the 90/10 threshold without exceeding it, while the two-input states stay far below the unanimous state. The same ceilings apply to every amplitude-encoded gate in which, for some pair of inputs, only one of their four combinations gives a logic 1, such as AND and NOR. Direct design relies on exactly this superposition. Driving the film into the nonlinear regime lifts the bound but makes direct design considerably harder, whereas inverse design finds a working configuration of the 49 coils directly in the experiment, using the actual nonlinear response of the device instead of a model of it.

\subsection{Nonlinear mechanism}
We attribute the nonlinearity that opens the gap between the linear ceiling and the measured contrast of \qty{11.1}{\decibel} mainly to the nonlinear frequency shift of the spin waves~\cite{gurevich1996book}: a larger spin-wave amplitude opens the precession cone, which reduces the effective saturation magnetization and shifts the dispersion, as in the nonlinear directional coupler~\cite{halfadder2020directionalcoupler} and in the deeply nonlinear excitation of short spin waves~\cite{nonlinearexcitation2023wang}. At \qty{23}{\dBm} per input, the pattern of the spin-wave amplitude in the device therefore writes a pattern of the effective magnetization in addition to the field landscape of the coils, and this pattern depends on which inputs are active. The decrease of the objective and of the contrast above \qty{23}{\dBm} is attributed to four-magnon scattering, which transfers energy to other magnon modes and increases the effective damping at high amplitudes~\cite{gurevich1996book,magnontransistor2014chumak,limiter2025davidkova}. Heating of the film by the microwave power also reduces the saturation magnetization, mainly around the active inputs. Like the nonlinear shift, it changes the local dispersion where the spin-wave power is high and depends on which inputs are active, so that a thermal contribution to the state-dependent response cannot be excluded in the present continuous-wave measurement. The two mechanisms differ in their time scales, below a microsecond for the nonlinear shift and milliseconds to seconds for heating, and can be separated by pulsed measurements, which is the subject of future work.

\subsection{Power and currents}
The input power of \qty{23}{\dBm} per input, i.e. \qty{200}{\milli\watt}, is a consequence of the millimeter-scale device. The power needed to reach a given precession angle scales with the group velocity and with the cross section of the spin wave, given by the film thickness and the transducer length~\cite{halfadder2020directionalcoupler,limiter2025davidkova}. In addition, narrower transducers concentrate the Oersted field of the same rf current into a smaller volume. Thinner films and shorter and narrower transducers therefore reach the nonlinear regime at much lower power: in \qty{200}{\nano\meter}-wide YIG waveguides, nonlinear frequency shifts of more than \qty{2}{\giga\hertz} have been reached~\cite{nonlinearexcitation2023wang}. The dc currents of the coils are likewise a property of the present proof-of-concept platform. Holding the configuration of Fig.~\ref{fig:operation} takes about \qty{0.1}{\watt} in the coils and about \qty{0.3}{\watt} including the PCB traces. Every coil also needs its own current line, and the coil size sets the resolution of the field landscape. In a nanoscale device, the coils can be replaced by nonvolatile elements such as nanomagnets~\cite{invdesign2021neuralnetwork,reconfigurable2022gartside} or written magnetic domains~\cite{spintexture2018albisetti}, which need no current line and could still be trained in the experiment, at the cost of slower reconfigurability.

\subsection{Cascading and clock rate}
A gate can drive a next gate if its output is a valid input: the logic-0 states must be separated from the logic-1 states (separation), all logic-1 states must have the same amplitude (equal logic-1 levels) and the same phase (phase consistency), and the output must be restored to the input power (gain)~\cite{miller2010opticaltransistors}. In a linear system, each input adds a fixed contribution to the output, so the output cannot take only the two values that a valid input requires once two inputs both affect it. No linear wave system, however complex, can therefore realize a gate with two or more inputs whose output is a valid input of the next gate. The gate presented here fulfills separation and equal logic-1 levels, which no linear majority gate can in either encoding. Two steps remain. The strongest logic-1 output lies \qty{30.7}{\decibel} below the input power, so that an amplifier with a gain of about \qty{31}{\decibel} is needed between two stages, and correspondingly more for fan-out. The logic-1 phases span \qty{129}{\degree}. Since the objective alone defines the target, phase consistency can be added to it, but whether it can be reached together with separation and equal logic-1 levels in the same device remains open. In addition, input-output isolation requires nonreciprocity, which inverse design has produced in simulation~\cite{invdesign2021magnonicdevices}. For pulsed operation, the bandwidth of \qty{0.71}{\mega\hertz} limits the clock rate to the same order, since the pulses have to be longer than about $1/\Delta f \approx \qty{1.4}{\micro\second}$, still much longer than the \qty{0.14}{\micro\second} that the spin waves need to cross the device. The bandwidth is set by how fast the phase accumulated over the device changes with frequency. This rate is proportional to the travel time, so the bandwidth scales with its inverse and is about one tenth of it here. Micrometer-scale devices with group velocities of a few kilometers per second have travel times of a few nanoseconds and thus reach clock rates of tens of MHz, and GHz clock rates require submicrometer devices. The bandwidth can also be traded against contrast by widening the optimized window.

\section{Conclusion}
\label{sec:conclusion}
In conclusion, we have demonstrated an amplitude-encoded three-input majority gate by optimizing a reconfigurable magnetic field landscape directly in the experiment. At an input power of \qty{23}{\dBm} per input, all input states satisfy the 90/10 condition over a bandwidth of \qty{0.71}{\mega\hertz}. Within the optimized window of \qty{0.5}{\mega\hertz}, the worst-case contrast ratio of \qty{11.1}{\decibel} lies \qty{5}{\decibel} above the ceiling of \qty{6.02}{\decibel} that linear superposition imposes on any amplitude-encoded majority gate. The same optimization in the linear regime stays below this ceiling, and the nonlinear regime sets in between \qty{7.5}{\dBm} and \qty{15}{\dBm}. In contrast to phase-encoded spin-wave majority gates, the output of this gate has equal logic-1 levels and is read by a power measurement. It is formed by the input waves themselves, without a pump antenna~\cite{cascadedlogic2026guo}. Before it can drive a next gate, the output still has to be amplified by about \qty{31}{\decibel} and brought to a common phase, which can be targeted by retraining the same device. Beyond logic, the objective alone defines the target input-output mapping, and the nonlinear regime increases the computational power of spin-wave interference~\cite{invdesign2021neuralnetwork,invdesign2025universaldevice}, which makes the platform a candidate for neuromorphic computing. We believe that inverse design in the experiment is the way to the nonlinear magnonic circuits that direct design cannot reach.

\vspace*{\baselineskip}
\begin{acknowledgments}
We thank Gabriel Schw\"obel (RPTU Kaiserslautern-Landau) for sharing the design of his permanent-magnet yoke setup and for helpful discussions. We acknowledge the efforts of ElbaTech Srl in the development of the custom-made multichannel current sources. This research was funded in whole or in part by the Austrian Science Fund (FWF) [10.55776/PAT3864023, 10.55776/PIN1434524]. A.C. acknowledges the support of COST Action CA23136 (CHIROMAG). For open access purposes, the authors have applied a CC BY public copyright license to any author-accepted manuscript version arising from this submission.
\end{acknowledgments}

\section*{Data Availability}
The data that support the findings of this article are available from the authors upon reasonable request.

\bibliography{majority_gate_refs}

\end{document}